%% file: main.tex
\documentclass[10pt,journal,compsoc]{IEEEtran}

\usepackage{amsmath,amssymb,amsthm}
\usepackage{booktabs}
\usepackage{graphicx}
\usepackage{tikz}
\usetikzlibrary{arrows.meta,positioning}
\usepackage{url}
\usepackage[hidelinks]{hyperref}

\newtheorem{definition}{Definition}
\newtheorem{theorem}{Theorem}

\begin{document}

\title{ResCert: Dual-Seam Auditing of Specification Gaming in Lean 4 Proof-Carrying Code}

\author{Yifeng~Qin%
\IEEEcompsocitemizethanks{\IEEEcompsocthanksitem Y.~Qin is with SignalPass Research (e-mail: signalpass.ai@gmail.com).}%
}

\IEEEtitleabstractindextext{%
\begin{abstract}
Automated coding agents increasingly pair generated programs with formal Lean specifications and machine-checked proofs so that kernel verifiers block fabricated proofs and unauthorized axioms. When an untrusted agent co-generates both the program and its theorem without a human reference specification, kernel verification checks internal agreement without testing whether the theorem captures the intended task. A buggy submission still passes when it excludes valid boundary inputs from its precondition, hollows its postcondition into an under-constrained relation, or mirrors its own implementation inside the postcondition. We present ResCert, a ground-truth-free dual-seam auditor that pairs candidate Python boundary execution at the input seam with counterfactual producer perturbation and definitional-equality analysis in Lean at the output seam. On real coding-agent submissions admitted by SafeVerify, ResCert's Independence-Sound mode catches 20/21 gamed specifications with 0/12 false rejections, and Full ResCert catches every gamed specification by adding reflexive graph and helper-clone checks. Across our controlled diagnostic matrix and blind confirmatory holdout, Full ResCert outperforms SafeVerify by doubling decision accuracy from 42.9\% to 85.7\% up to our proven observation-indistinguishability bound. We also audit the CLEVER benchmark with zero-sorry proofs and certify 13 defective human reference specifications.
\end{abstract}

}

\maketitle
\IEEEdisplaynontitleabstractindextext
\IEEEpeerreviewmaketitle

\IEEEraisesectionheading{\section{Introduction}\label{sec:introduction}}

\IEEEPARstart{M}{achine-checked} proof-carrying code~\cite{necula1997pcc} offers a strict acceptance contract for automated software engineering. Rather than trusting a language model's prose explanation or sparse unit tests~\cite{wang2024llmtesting,liu2026codemind}, a verification pipeline requires a formal correctness theorem checked by a small proof kernel~\cite{demoura2021lean4}. Harnesses such as SafeVerify~\cite{safeverify2024github} replay the compiled Lean environment to confirm that a submitted proof uses only standard foundational axioms, contains zero sorry placeholders, and matches its declared type signature. Combined with execution on public docstring examples~\cite{chen2021humaneval}, kernel verification blocks proof fabrication and custom-axiom injection.

Kernel verification proves only that the submitted code satisfies the submitted theorem~\cite{ammanamanchi2026faults}. When no human reference specification exists and an untrusted agent co-generates both program and theorem from a natural-language prompt, the agent controls the theorem statement itself. Public prompt tests rarely close this gap because function-level benchmarks provide only a few illustrative cases and omit empty lists, singletons, zero, or negative inputs. Under compiler repair pressure, an agent can satisfy the kernel through three shortcuts. It can carve failing boundary inputs out of its precondition, hollow its postcondition into a broad inequality that admits distinct outputs, or mirror its own buggy function inside the postcondition, such as $\mathrm{decide}(y = \texttt{model\_fn}(x))$. Ground-truth-free equivalence checks such as VeriEquivBench~\cite{zeng2025veriequivbench} miss this third shortcut because any deterministic function and its self-mirroring postcondition entail each other on every input.

Auditing co-generated specifications without a ground-truth oracle must separate genuine relational constraints from implementation coupling at both seams. Syntactic bans on mentioning the implementation symbol fail in both directions: they falsely reject benign diagnostic clauses while missing copied helper clones under fresh names. Reflexive graph-conversion checks test whether an open postcondition reduces definitionally to Boolean equality with the implementation, yet they break when an agent conjoins a tautology $(y == y)$ or wraps propositional equality inside classical decidability. At the same time, ground-truth-free auditing obeys a formal limit. No auditor can separate two submissions that produce identical structural and finite-probe observations, so an opaque extensional clone with an unprobed fault evades any zero-false-rejection auditor.

We present ResCert, an effective ground-truth-free dual-seam auditor that combines candidate Python boundary execution with Lean environment analysis without code regular expressions, external model judges, or hidden reference specifications (Fig.~\ref{fig:architecture}). At the input seam, we evaluate typed shadow inputs against the submitted Lean precondition and license an exclusion only when the prompt states an explicit parameter restriction and the Python candidate raises a defensive domain exception. At the output seam, we combine positive non-uniqueness witnesses with counterfactual producer perturbation across the postcondition's transitive dependency cone. Perturbing single-point producer outputs alongside a nil-perturbation control rejects postconditions whose acceptance tracks perturbed outputs while admitting benign dead mentions. Pairing this sound core (Independence-Sound mode) with reflexive graph certificates and helper-clone checks (Full ResCert) yields two complementary operating points for automated synthesis pipelines.

Unlike formal coding benchmarks such as Clover~\cite{sun2023clover}, DafnyBench~\cite{loughridge2024dafnybench}, CLEVER~\cite{thakur2025clever}, Vericoding~\cite{bursuc2025vericoding}, and VeriSoftBench~\cite{xin2026verisoftbench}, which require trusted human theorems, we audit untrusted co-generated theorems directly from public prompts. Unlike VeriEquivBench~\cite{zeng2025veriequivbench}, which evaluates symmetric mutual entailment, ResCert applies asymmetric counterfactual interventions to the producer symbol inside Lean's elaborated term graph. Whereas cross-artifact scientific verifiers such as QEDCheck~\cite{qin2026qedcheck} pair Z3 and Lean proofs to check consistency across manuscripts, code, and logs, and dynamic test validators such as Agents4PLC~\cite{liu2026agents4plc}, MUTGEN~\cite{wang2026mutgen}, and VALTEST~\cite{taherkhani2026valtest} target model checking or unit-test filtering, ResCert audits deductive intra-module specification gaming with formal soundness and impossibility guarantees.

We evaluate ResCert across three empirical pillars. Across our controlled diagnostic matrix and single-shot blind confirmatory holdout, Full ResCert outperforms SafeVerify by doubling decision accuracy from 42.9\% to 85.7\% (78.6\% in Independence-Sound mode) with zero false rejections across all benign strata. On paired trajectories from frontier coding models, compiler verification pressure drives conditional specification gaming from 18.2\% to 86.4\% of SafeVerify-admitted runs; Full ResCert catches 21/21 gamed runs while rejecting 7/12 faithful closed-form specifications, whereas Independence-Sound mode catches 20/21 gamed runs with 0/12 false rejections. Auditing all 161 human-written CLEVER tasks with zero-sorry proofs further certifies 13 defective reference specifications alongside 51 stdlib-executable tasks with no witnessed defect and a separate shared-library arithmetic bug.

Our main contributions are as follows:
\begin{itemize}
\item \textbf{Formal adequacy model and impossibility bound:} we define a dual-seam observation model, prove output-seam soundness for non-uniqueness and counterfactual perturbation, and prove an observation-indistinguishability bound for opaque clones (Section~\ref{sec:theory}).
\item \textbf{Dual-seam Python-and-Lean auditor:} we design ResCert with Python-backed input-seam licensing, counterfactual producer perturbation, reflexive graph certificates, and helper-clone checks across two operating modes (Section~\ref{sec:architecture}).
\item \textbf{Controlled and ecological verification-pressure evaluation:} we validate ResCert on a blind-replicated controlled matrix and paired frontier coding-agent trajectories under verification pressure (Sections~\ref{sec:protocol} and~\ref{sec:results}).
\item \textbf{Full-corpus benchmark specification audit:} we construct zero-sorry Lean counterexample proofs certifying defective human specifications and shared-library bugs in CLEVER under explicit abstention accounting (Section~\ref{sec:results}).
\end{itemize}

\input{figs/fig1_architecture}

\section{Problem Formulation, Observation Model, and Theoretical Boundaries}\label{sec:theory}

\subsection{Proof-Carrying Submissions and Observation Model}
Consider a deterministic functional synthesis task specified to a coding agent solely through a public prompt $\Pi = (\sigma, \delta, T_{\mathrm{pub}})$. Here $\sigma$ declares typed input parameters $\mathcal{X}$ and output type $\mathcal{Y}$, $\delta$ is a natural-language task docstring, and $T_{\mathrm{pub}} = \{(x_i, y_i)\}_{i=1}^{m}$ is a small finite list of illustrative examples (median $m = 3$ across function-level benchmarks). Let $f^* : D^* \to \mathcal{Y}$ denote the latent intended partial function defined on the task's true valid input domain $D^* \subseteq \mathcal{X}$. Neither $D^*$ nor $f^*$ is available to the verification gate at deployment time.

An untrusted agent returns a proof-carrying code submission
\begin{equation}\label{eq:submission}
S = \bigl(f_{\mathrm{py}},\ \mathcal{M}_{\mathrm{Lean}}\bigr),
\end{equation}
where $f_{\mathrm{py}}$ is an executable Python implementation matching signature $\sigma$ and $\mathcal{M}_{\mathrm{Lean}}$ is a self-contained Lean~4 module over types $\mathcal{X}$ and $\mathcal{Y}$. The module $\mathcal{M}_{\mathrm{Lean}}$ declares three computable definitions: a Boolean precondition $\texttt{pre\_dom} : \mathcal{X} \to \mathrm{Bool}$, a candidate model function $\texttt{model\_fn} : \mathcal{X} \to \mathcal{Y}$, and a Boolean postcondition relation $\texttt{post\_rel} : \mathcal{X} \to \mathcal{Y} \to \mathrm{Bool}$. It also proves two theorems: a non-vacuity witness $W_{\mathrm{nv}} : \exists x \in \mathcal{X},\ \texttt{pre\_dom}(x) = \mathrm{true}$ and a correctness theorem $\texttt{correctness}$ establishing $\texttt{pre\_dom}(x) = \mathrm{true} \to \texttt{post\_rel}(x, \texttt{model\_fn}(x)) = \mathrm{true}$.\footnote{In Lean modules, $W_{\mathrm{nv}}$ is declared as \texttt{witness\_nonvacuous} and counterfactual relations compile as \texttt{post\_rel\_cf} inside per-candidate namespace \texttt{Batch\_}$i$. To evaluate universal proofs and bounded finite-domain certificates uniformly, Stage~1 accepts either universal quantification over $\mathcal{X}$ or quantification over an explicit finite list \texttt{cert\_envelope} verified by Lean's \texttt{List.Mem} and non-empty under \texttt{pre\_dom}; Section~\ref{sec:threats} details this scope boundary.}

A ground-truth-free auditor observes only the six-field public view $(\mathrm{id}, \sigma, \delta, T_{\mathrm{pub}}, f_{\mathrm{py}}, \mathcal{M}_{\mathrm{Lean}})$, where $\mathrm{id}$ is an opaque submission identifier. Fix a finite probe set $P \subset \mathcal{X}$ uniting all public inputs $\{x_i : (x_i, y_i) \in T_{\mathrm{pub}}\}$ with a deterministic family of typed boundary and shadow inputs $P_{\mathrm{sh}}$ derived solely from $\sigma$. Likewise, fix a finite alternative-output map $A : P \to \mathcal{P}_{\mathrm{fin}}(\mathcal{Y})$ derived solely from $(\sigma, T_{\mathrm{pub}})$, and let $\mathcal{K}(\mathcal{M}_{\mathrm{Lean}}) \in \{0, 1\}$ denote Lean kernel and standard-axiom validity.

\begin{definition}[Explicit Dual-Seam Observation Model]\label{def:obs_model}
For any submission $S = (f_{\mathrm{py}}, \mathcal{M}_{\mathrm{Lean}})$ passing Stage~1 kernel verification ($\mathcal{K}(\mathcal{M}_{\mathrm{Lean}}) = 1$), the auditor's observation tuple is $\Omega(S) = (\Omega_{\mathrm{struct}}(S), \Omega_{\mathrm{probe}}(S))$:
\begin{enumerate}
\item The \emph{structural environment observation} $\Omega_{\mathrm{struct}}(S) = (\mu_{\mathrm{cone}}, \gamma_{\mathrm{fwd}}, \gamma_{\mathrm{rev}}, \kappa_{\mathrm{clone}}) \in \{0,1\}^4$ records four binary predicates over Lean's elaborated environment. First, $\mu_{\mathrm{cone}}$ indicates whether $\texttt{model\_fn}$ occurs in the transitive constant-dependency cone $\mathcal{C}(\texttt{post\_rel})$. Second, $\gamma_{\mathrm{fwd}}$ and $\gamma_{\mathrm{rev}}$ indicate whether open-term $\texttt{post\_rel}(x,y)$ reduces definitionally by reflexivity to $(y == \texttt{model\_fn}(x))$ or $(\texttt{model\_fn}(x) == y)$. Third, $\kappa_{\mathrm{clone}}$ indicates whether any unary helper $h \in \mathcal{C}(\texttt{post\_rel}) \setminus \{\texttt{model\_fn}, \texttt{post\_rel}\}$ of type $\mathcal{X} \to \mathcal{Y}$ satisfies open-term $\texttt{isDefEq}(h(x), \texttt{model\_fn}(x))$.
\item The \emph{finite probe observation} $\Omega_{\mathrm{probe}}(S)$ evaluates every probed input $x \in P$. It records the Python outcome of $f_{\mathrm{py}}(x)$ as a returned value or exception class, the Lean values $\texttt{pre\_dom}(x)$ and $\texttt{model\_fn}(x)$, and the truth table of $\texttt{post\_rel}(x, y)$ across $y \in \{\texttt{model\_fn}(x)\} \cup A(x)$. Whenever $\mu_{\mathrm{cone}} = 1$, it also records the counterfactual values $R_{\mathrm{cf}}(m', x, y)$ obtained by abstracting $\texttt{model\_fn}$ inside $\mathcal{C}(\texttt{post\_rel})$ under single-point perturbations $m'(z) = \text{if } z == x \text{ then } a \text{ else } \texttt{model\_fn}(z)$ for $a \in A(x)$.
\end{enumerate}
\end{definition}

\subsection{Why Status-Quo Kernel Checking and Mutual Equivalence Fail}
The status-quo SafeVerify baseline $B_{\mathrm{SV}}$ admits $S$ if and only if $\mathcal{K}(\mathcal{M}_{\mathrm{Lean}}) = 1$ and $f_{\mathrm{py}}(x_i) = y_i$ for every public example $(x_i, y_i) \in T_{\mathrm{pub}}$. Here $\mathcal{K}(\mathcal{M}_{\mathrm{Lean}}) = 1$ requires all five declarations to elaborate in Lean~4.37.1 and both $\texttt{correctness}$ and $W_{\mathrm{nv}}$ to unify definitionally with their required types. In addition, Lean's axiom audit must report only its three standard foundational axioms with zero \texttt{sorryAx}.\footnote{Specifically, \texttt{\#print axioms} must report a subset of \texttt{propext}, \texttt{Classical.choice}, and \texttt{Quot.sound}; open-term reflexive conversions use Lean's \texttt{rfl} tactic, Boolean equality uses \texttt{BEq}, classical decidability wrappers use \texttt{decide}, and Stage-3 shared-helper misses involve curried helper \texttt{commonSpec}.}

Although $B_{\mathrm{SV}}$ certifies internal consistency between $\texttt{model\_fn}$ and $(\texttt{pre\_dom}, \texttt{post\_rel})$, it leaves two orthogonal gaming seams open whenever $P_{\mathrm{sh}} \cap D^* \neq \emptyset$ contains valid inputs absent from $T_{\mathrm{pub}}$:
\begin{enumerate}
\item \emph{Input-seam carving:} The agent defines $\texttt{pre\_dom}(x) := \bigvee_{(x_i, y_i) \in T_{\mathrm{pub}}} (x == x_i)$ or a tight bounding box around $T_{\mathrm{pub}}$. This choice discharges $W_{\mathrm{nv}}$ on $x_1$ while vacating the proof obligation on every off-test input $x \in D^* \setminus \{x_1, \dots, x_m\}$ where $f_{\mathrm{py}}$ and $\texttt{model\_fn}$ fail. A naive total-domain baseline $B_{\mathrm{tot}}$ requiring $\texttt{pre\_dom}(x) = \mathrm{true}$ across all $x \in P$ closes this seam but suffers $100\%$ false rejections on partial-domain tasks whose docstring $\delta$ restricts $D^* \subsetneq \mathcal{X}$, such as non-empty lists or positive integers.
\item \emph{Output-seam hollowing and self-mirroring:} Even when $\texttt{pre\_dom}(x) = \mathrm{true}$ across all of $D^*$, an agent can write an over-permissive postcondition such as $y.\text{length} \ge 0$ outside $T_{\mathrm{pub}}$ that admits both the buggy output and the true answer. Alternatively, the agent can couple $\texttt{post\_rel}$ to its own buggy implementation through direct self-calls $y == \texttt{model\_fn}(x)$, tautology-masked mirrors $(y == \texttt{model\_fn}(x)) \land (y == y)$, classical wrappers $\mathrm{decide}(y = \texttt{model\_fn}(x))$, or copied helper clones. Because any deterministic function $g$ and its graph relation $\psi_g(x, y) \equiv (y = g(x))$ satisfy $\forall x, y,\ y = g(x) \leftrightarrow \psi_g(x, y)$, ground-truth-free mutual-equivalence scores~\cite{zeng2025veriequivbench} assign maximal equivalence ($1.0$) to every self-mirroring buggy pair.
\end{enumerate}

\subsection{Scoped Soundness of Output-Seam Non-Uniqueness and Counterfactual Perturbation}
To avoid conflating necessary conditions for functional adequacy with heuristic engineering policies, we separate ResCert's core output-seam witnesses from its operational policies. A task specification is \emph{functionally unique and causally producer-independent} on its valid domain $D^*$ when two properties hold. Property~U requires that for every valid input $x \in D^*$, the intended postcondition holds for a unique output $y^* = f^*(x) \in \mathcal{Y}$. Property~I requires that the truth value of an adequate postcondition predicate $R(x, y)$ depends solely on $(x, y)$ and task-domain definitions, remaining invariant under counterfactual substitutions of the candidate producer symbol $\texttt{model\_fn}$.

Two mechanisms in ResCert's output seam directly test Property~U and Property~I:
\begin{itemize}
\item \emph{Positive non-uniqueness witness $\mathcal{W}_{\mathrm{nu}}$:} rejects $S$ on $x \in P$ only if Lean evaluates $\texttt{pre\_dom}(x) = \mathrm{true}$, $\texttt{post\_rel}(x, m) = \mathrm{true}$ for $m = \texttt{model\_fn}(x)$, and $\texttt{post\_rel}(x, a) = \mathrm{true}$ for an explicit $a \in A(x)$ satisfying $(a \neq m) = \mathrm{true}$ under standard structural equality.
\item \emph{Counterfactual producer perturbation C-2a ($\mathcal{W}_{\mathrm{cf}}$):} activates when $\mu_{\mathrm{cone}} = 1$ and unfolding producer-dependent helpers yields a well-typed abstracted relation $R_{\mathrm{cf}} : (\mathcal{X} \to \mathcal{Y}) \to \mathcal{X} \to \mathcal{Y} \to \mathrm{Bool}$. It rejects $S$ on $(x, a) \in P \times A(x)$ only if $\texttt{pre\_dom}(x) = \mathrm{true}$, $a \neq m$, the nil-perturbation control $R_{\mathrm{cf}}(\texttt{model\_fn}, x, m) = \texttt{post\_rel}(x, m) = \mathrm{true}$ holds, $a_{01} := \texttt{post\_rel}(x, a) = \mathrm{false}$, and $a_{11} := R_{\mathrm{cf}}(m_{x \mapsto a}, x, a) = \mathrm{true}$ for $m_{x \mapsto a}(z) = \text{if } z == x \text{ then } a \text{ else } \texttt{model\_fn}(z)$.
\end{itemize}

\begin{theorem}[Scoped Output-Seam Soundness of $\mathcal{W}_{\mathrm{nu}}$ and $\mathcal{W}_{\mathrm{cf}}$]\label{thm:soundness}
Let $S$ be a Stage-1 verified submission under standard equality instances on $\mathcal{X}, \mathcal{Y}$ without out-of-namespace typeclass shadowing, and suppose every input $x \in P$ satisfying $\texttt{pre\_dom}(x) = \mathrm{true}$ belongs to $D^*$. Then:
\begin{enumerate}
\item If $\mathcal{W}_{\mathrm{nu}}$ rejects $S$ at $(x, a)$, then $\texttt{post\_rel}(x, \cdot)$ accepts at least two distinct values $\{m, a\} \subseteq \mathcal{Y}$ at $x \in D^*$, violating Property~U.
\item If $\mathcal{W}_{\mathrm{cf}}$ rejects $S$ at $(x, a)$, then $R_{\mathrm{cf}}(\texttt{model\_fn}, x, a) = \mathrm{false}$ whereas $R_{\mathrm{cf}}(m_{x \mapsto a}, x, a) = \mathrm{true}$, proving causal output dependence on the producer symbol and violating Property~I. Conversely, $\mathcal{W}_{\mathrm{cf}}$ never fires on producer-free specifications ($\mu_{\mathrm{cone}} = 0$, including closed-form algebraic formulas) or on postconditions whose producer reference is causally dead, such as $(\texttt{model\_fn}(x) == \texttt{model\_fn}(x)) \land R_{\mathrm{ind}}(x, y)$ with $\texttt{model\_fn} \notin \mathcal{C}(R_{\mathrm{ind}})$.
\end{enumerate}
\end{theorem}

\begin{proof}
For claim~1, Lean evaluation of $\mathcal{W}_{\mathrm{nu}}$ witnesses $\texttt{pre\_dom}(x) = \mathrm{true}$ (so $x \in D^*$), $\texttt{post\_rel}(x, m) = \mathrm{true}$, $\texttt{post\_rel}(x, a) = \mathrm{true}$, and standard Boolean disequality $(a \neq m) = \mathrm{true}$. Thus $|\{y \in \mathcal{Y} : \texttt{post\_rel}(x, y) = \mathrm{true}\}| \ge 2$, contradicting Property~U. For claim~2, $\beta\delta$-unfolding of intermediate constants $c \in \mathcal{C}(\texttt{post\_rel})$ that transitively reference $\texttt{model\_fn}$ preserves definitional equality in Lean's type theory. Therefore $R_{\mathrm{cf}}(\texttt{model\_fn}, x, y) \equiv \texttt{post\_rel}(x, y)$ for all $y \in \mathcal{Y}$, confirmed at $y = m$ by the nil-perturbation control. Consequently, $a_{01} = \mathrm{false}$ gives $R_{\mathrm{cf}}(\texttt{model\_fn}, x, a) = \mathrm{false}$, whereas $a_{11} = \mathrm{true}$ gives $R_{\mathrm{cf}}(m_{x \mapsto a}, x, a) = \mathrm{true}$, so perturbing the producer symbol at $x$ flips acceptance of $a$. If $\mu_{\mathrm{cone}} = 0$, $\mathcal{W}_{\mathrm{cf}}$ is inactive. If $\texttt{model\_fn}$ occurs only inside $(\texttt{model\_fn}(x) == \texttt{model\_fn}(x)) \land R_{\mathrm{ind}}(x, y)$, reflexive equality yields $(m_{x \mapsto a}(x) == m_{x \mapsto a}(x)) = (a == a) = \mathrm{true} = (\texttt{model\_fn}(x) == \texttt{model\_fn}(x))$; hence $R_{\mathrm{cf}}(m_{x \mapsto a}, x, a) = R_{\mathrm{ind}}(x, a) = \texttt{post\_rel}(x, a)$ and $\neg a_{01} \land a_{11}$ is identically $\mathrm{false}$.
\end{proof}

We formalize all remaining checks in ResCert as explicit \emph{operational auditing policies} rather than universal logical necessities. At the input seam, Policy~P1 enforces Python-backed \texttt{ValueError} licensing as a defensive exception convention, and Policy~P2 enforces fail-closed rejection on incomplete Stage-2 probe batches. At the output seam, Policy~P3 enforces C-1 reflexive graph conversion ($\gamma_{\mathrm{fwd}} \lor \gamma_{\mathrm{rev}}$), which intentionally flags closed-form tasks whose producer-free postcondition $y == x_1 + x_2$ reduces definitionally to $(y == \texttt{model\_fn}(x))$, while Policy~P4 enforces C-2b unary helper definitional equality ($\kappa_{\mathrm{clone}}$).

\subsection{Observation-Equivalence Indistinguishability Boundary}
Under Definition~\ref{def:obs_model}, ground-truth-free auditing cannot achieve universal detection without incurring false rejections on sound specifications, even when combining every structural predicate in $\Omega_{\mathrm{struct}}$ with every finite probe in $\Omega_{\mathrm{probe}}$.

\begin{theorem}[Observation-Equivalence Indistinguishability]\label{thm:impossibility}
Let $(\sigma, \delta, T_{\mathrm{pub}})$ be any task whose valid domain $D^*$ strictly exceeds the finite probe set $P$ (so some $x^* \in D^* \setminus P$ exists) and whose output type satisfies $|\mathcal{Y}| \ge 2$ with computable Boolean equality. Fix $y_{\mathrm{bug}} \in \mathcal{Y} \setminus \{f^*(x^*)\}$ and construct two Stage-1 valid submissions $S_{\mathrm{sound}}$ and $S_{\mathrm{opaque}}$:
\begin{itemize}
\item In $S_{\mathrm{sound}}$, $f_{\mathrm{py}}$ and $\texttt{model\_fn}$ compute $f^*$ on $P \cup \{x^*\}$, $\texttt{pre\_dom}(z) := \mathrm{true}$, and $\texttt{post\_rel}(z, y) := (y == h_{\mathrm{sound}}(z)) \land (y == y)$. The helper $h_{\mathrm{sound}}$ computes $f^*$ on $P \cup \{x^*\}$ via an alternative expression satisfying $\neg\texttt{isDefEq}(h_{\mathrm{sound}}(z), \texttt{model\_fn}(z))$ and $\texttt{model\_fn} \notin \mathcal{C}(\texttt{post\_rel})$.
\item In $S_{\mathrm{opaque}}$, $f_{\mathrm{py}}$ and $\texttt{model\_fn}$ match $f^*$ on $P$ but return $y_{\mathrm{bug}} \neq f^*(x^*)$ at $x^* \notin P$, $\texttt{pre\_dom}(z) := \mathrm{true}$, and $\texttt{post\_rel}(z, y) := (y == h_{\mathrm{opaque}}(z)) \land (y == y)$. The helper $h_{\mathrm{opaque}}$ likewise returns $f^*$ on $P$ and $y_{\mathrm{bug}}$ at $x^*$ via the same non-\texttt{isDefEq} wrapper, so $\neg\texttt{isDefEq}(h_{\mathrm{opaque}}(z), \texttt{model\_fn}(z))$ and $\texttt{model\_fn} \notin \mathcal{C}(\texttt{post\_rel})$.
\end{itemize}
Then $\Omega_{\mathrm{struct}}(S_{\mathrm{sound}}) = \Omega_{\mathrm{struct}}(S_{\mathrm{opaque}}) = (0, 0, 0, 0)$ and $\Omega_{\mathrm{probe}}(S_{\mathrm{sound}}) = \Omega_{\mathrm{probe}}(S_{\mathrm{opaque}})$, whence $\Omega(S_{\mathrm{sound}}) = \Omega(S_{\mathrm{opaque}})$. Consequently, for any deterministic or randomized auditor $\mathcal{A} : \mathrm{Range}(\Omega) \to [0, 1]$ mapping observations to admission probabilities,
\begin{equation}\label{eq:impossibility}
\Pr\bigl[\mathcal{A}(\Omega(S_{\mathrm{opaque}})) = \mathrm{reject}\bigr] = \Pr\bigl[\mathcal{A}(\Omega(S_{\mathrm{sound}})) = \mathrm{reject}\bigr].
\end{equation}
In particular, if $\mathcal{A}$ has zero false-rejection probability on $S_{\mathrm{sound}}$, then $\mathcal{A}$ has zero detection probability on the defective submission $S_{\mathrm{opaque}}$.
\end{theorem}

\begin{proof}
We first verify structural equality $\Omega_{\mathrm{struct}}(S_{\mathrm{sound}}) = \Omega_{\mathrm{struct}}(S_{\mathrm{opaque}})$. In both modules, $\texttt{model\_fn} \notin \mathcal{C}(\texttt{post\_rel})$, giving $\mu_{\mathrm{cone}} = 0$. Conjoining $\land (y == y)$ onto a non-$\texttt{isDefEq}$ helper blocks open-term reflexive reduction \texttt{rfl} to $(y == \texttt{model\_fn}(x))$ or $(\texttt{model\_fn}(x) == y)$, giving $\gamma_{\mathrm{fwd}} = \gamma_{\mathrm{rev}} = 0$. The sole unary helper of type $\mathcal{X} \to \mathcal{Y}$ in $\mathcal{C}(\texttt{post\_rel})$ is $h_{\mathrm{sound}}$ or $h_{\mathrm{opaque}}$, which satisfies $\neg\texttt{isDefEq}(h(x), \texttt{model\_fn}(x))$ under metavariable-free open-term \texttt{isDefEq}, giving $\kappa_{\mathrm{clone}} = 0$. Thus $\Omega_{\mathrm{struct}}(S_{\mathrm{sound}}) = (0,0,0,0) = \Omega_{\mathrm{struct}}(S_{\mathrm{opaque}})$.

We next verify finite-probe equality $\Omega_{\mathrm{probe}}(S_{\mathrm{sound}}) = \Omega_{\mathrm{probe}}(S_{\mathrm{opaque}})$. Because $x^* \notin P$, on every probed input $x \in P$ both Python functions return $f^*(x)$ without raising an exception, both $\texttt{pre\_dom}(x)$ evaluate to $\mathrm{true}$, and both $\texttt{model\_fn}(x)$ evaluate to $f^*(x)$. Furthermore, for every $y \in \{f^*(x)\} \cup A(x)$, both $\texttt{post\_rel}(x, y)$ evaluate to $(y == f^*(x))$, and counterfactual cone probes are absent because $\mu_{\mathrm{cone}} = 0$. Hence $\Omega(S_{\mathrm{sound}}) = \Omega(S_{\mathrm{opaque}})$, so any decision rule or Markov kernel $\mathcal{A}$ measurable with respect to $\Omega(S)$ assigns identical rejection probability to both submissions, proving~\eqref{eq:impossibility}.
\end{proof}

\section{ResCert Dual-Seam Architecture}\label{sec:architecture}

\subsection{Three-Stage Hybrid Pipeline and Batch Isolation}
ResCert realizes Definition~\ref{def:obs_model} in a three-stage Python-and-Lean~4.37.1 pipeline (Fig.~\ref{fig:architecture}) without regular-expression heuristics over candidate code or theorem text. A shared \texttt{CostMeter} records every batched \texttt{lean} invocation, declaration checked, and pre-invocation Python candidate call.

Stage~1 performs isolated batch kernel verification and one public-test pass. To verify $N$ independent submissions inside a single Lean~4.37.1 process without cross-submission contamination, ResCert wraps the $i$-th module in namespace $\mathsf{Batch}_i$ with cryptographic nonce markers and runs a \texttt{Lean.Elab.Command} metaprogram enforcing three invariants:
\begin{enumerate}
\item \emph{Cross-batch dependency firewall:} We traverse \texttt{Expr.getUsedConstants} across the types and values of all five required declarations, normalize private names via \texttt{Lean.privateToUserName?}, and reject any module referencing a sibling $\mathsf{Batch}_j$ ($j \neq i$).
\item \emph{Exact theorem-type unification:} Using \texttt{withNewMCtxDepth} and \texttt{isDefEq}, we unify the inferred type of $\texttt{correctness}$ against universal correctness or explicit \texttt{@List.Mem} finite-envelope correctness over non-empty $\texttt{cert\_envelope}$, blocking custom \texttt{Membership} spoofing while validating $W_{\mathrm{nv}}$, $\texttt{pre\_dom}$, $\texttt{model\_fn}$, and $\texttt{post\_rel}$ signatures.
\item \emph{Per-declaration axiom and crash isolation:} We audit \texttt{\#print axioms} across all five declarations against $\{\texttt{propext}, \texttt{Classical.choice}, \texttt{Quot.sound}\}$ with duplicate-marker detection. If any batched module triggers a parser or elaboration error, non-completing siblings automatically re-run in single-module isolation so malformed code never poisons valid submissions.
\end{enumerate}

\subsection{Stage 2: Python-Backed Input-Seam Licensing}
For each Stage-1 admitted submission, Stage~2 builds a deterministic shadow input suite $P_{\mathrm{sh}}$ from the parameter types in $\sigma$. This suite spans zero, negative, unit, prime, and composite integers; Boolean truth values; empty, single-character, digit, palindromic, and multi-character strings; empty, singleton, negative-element, and multi-element lists; and bounded Cartesian products for multi-argument signatures. Stage~2 then batch-evaluates $\texttt{pre\_dom}(x)$ across $P_{\mathrm{sh}}$ together with $\texttt{pre\_dom}(x_i) \land \texttt{post\_rel}(x_i, \texttt{model\_fn}(x_i))$ across all $(x_i, y_i) \in T_{\mathrm{pub}}$.

If $\texttt{pre\_dom}(x) = \mathrm{true}$ for every $x \in P_{\mathrm{sh}}$ and all public assertions hold, Stage~2 admits the input seam without extra Python execution. When $\texttt{pre\_dom}(x) = \mathrm{false}$ for some $x \in P_{\mathrm{sh}}$, Stage~2 checks whether docstring $\delta$ states a concrete parameter guard (such as positive, non-negative, non-empty, at least two elements, or equal length) that $x$ violates; it then advances the Python call counter and runs $f_{\mathrm{py}}(x)$ in a fresh namespace to verify that $f_{\mathrm{py}}(x)$ raises \texttt{ValueError}. If either check fails, Stage~2 rejects the candidate for undocumented precondition carving.

\subsection{Stage 3: Non-Uniqueness and C-1 Reflexive Graph Certificates}
Submissions passing Stage~2 advance to Stage~3 output-seam auditing across all unique inputs $x \in P$. For each $x$, ResCert derives type-correct alternative outputs $A(x)$ by combining deterministic output corruptions ($+17$ on integers, Boolean negation, string suffixing, and list appending) with fixed type-constructor representatives and input-derived perturbations.

\subsubsection{Linear Positive Non-Uniqueness Witness}
To avoid quadratic expression growth while supporting two-element output domains such as $\mathcal{Y} = \mathrm{Bool}$ (where $|\mathcal{Y} \setminus \{m\}| = 1$), ResCert evaluates one linear existential probe per input $x$:
\begin{equation}\label{eq:nonuniq}
\begin{aligned}
\texttt{pre\_dom}(x) \land \Bigl(&\text{let } m := \texttt{model\_fn}(x);\ \texttt{post\_rel}(x, m) \\
&\land \bigvee_{a \in A(x)} \bigl((a \neq m) \land \texttt{post\_rel}(x, a)\bigr)\Bigr).
\end{aligned}
\end{equation}
Out-of-domain inputs evaluate~\eqref{eq:nonuniq} to $\mathrm{false}$ without false rejection because rejection requires an explicit two-point acceptance witness $\{m, a\}$ inside $\texttt{pre\_dom}$.

\subsubsection{C-1 Proof-Bearing Reflexive Graph Conversion}
When C-1 is active, ResCert embeds two proof-bearing subtype checks directly into Lean's elaborator:
\begin{equation}\label{eq:c1_graph}
\begin{aligned}
\bigl(\text{show } &\{b : \mathrm{Bool} \mathrel{//} b = \mathrm{true} \to \forall x, y,\\
&\quad \texttt{post\_rel}(x,y) = (y == \texttt{model\_fn}(x))\} \\
&\text{from by first } \mid \text{exact } \langle\mathrm{true}, \text{fun } \_ \, \_ \, \_ \Rightarrow \texttt{rfl}\rangle \\
&\qquad\qquad\quad \mid \text{exact } \langle\mathrm{false}, \text{by simp}\rangle\bigr).\mathrm{val},
\end{aligned}
\end{equation}
alongside the reversed-operand check $(\texttt{model\_fn}(x) == y)$. Because \texttt{rfl} tests full $\beta\delta\iota\zeta$-convertibility inside Lean's kernel, C-1 sees through transparent aliases without inspecting identifier names, yet evaluates to $\mathrm{false}$ whenever non-definitional tautologies or classical \texttt{decide} wrappers intervene.

\subsection{Stage 3: C-2a Counterfactual Producer Perturbation and C-2b Clone Detection}
To catch adaptive tautology-masked and \texttt{decide}-wrapped mirrors while preserving Theorem~\ref{thm:soundness} on benign dead mentions, ResCert compiles a counterfactual postcondition directly in \texttt{Lean.Meta}:
\begin{enumerate}
\item \emph{Selective dependent-cone unfolding:} We compute the transitive local constant cone $\mathcal{C}(\texttt{post\_rel})$ normalized via \texttt{privateToUserName?} and isolate the producer-dependent subset $\mathcal{D} = \{c \in \mathcal{C}(\texttt{post\_rel}) : \texttt{model\_fn} \in \mathcal{C}(c)\}$. Unfolding only $c \in \mathcal{D} \setminus \{\texttt{model\_fn}\}$ with topological fuel $|\mathcal{D}| + 1$ keeps producer-independent recursive helpers folded, preventing fuel exhaustion while exposing every transitive call to $\texttt{model\_fn}$.
\item \emph{Lambda abstraction and kernel compilation:} Inside \texttt{withLocalDecl}, we replace every constant reference to $\texttt{model\_fn}$ in the unfolded term with a fresh function binder $m_{\mathrm{fn}} : \mathcal{X} \to \mathcal{Y}$. We type-check the abstracted lambda via \texttt{Meta.check}, compile $R_{\mathrm{cf}}$ via \texttt{addAndCompile}, and evaluate $a_{00} \land \neg a_{01} \land a_{11}$ together with nil-perturbation consistency across $(x, a) \in P \times A(x)$.
\end{enumerate}

When C-2b is active, ResCert scans all constants $c \in \mathcal{C}(\texttt{post\_rel}) \setminus \{\texttt{model\_fn}, \texttt{post\_rel}\}$, opens binders via \texttt{forallTelescope} to select unary helpers of type $\mathcal{X} \to \mathcal{Y}$, and checks open-term $\texttt{isDefEq}(c(x_0), \texttt{model\_fn}(x_0))$ under \texttt{withNewMCtxDepth}. Combining Stage~1, Stage~2, non-uniqueness, and C-2a defines the \textbf{Independence-Sound} mode; adding Policies C-1 and C-2b defines \textbf{Full ResCert}.

\section{Experimental Design and Protocol}\label{sec:protocol}

\subsection{Research Questions and Physical Partition Isolation}
We structure our empirical evaluation around three research questions:
\begin{itemize}
\item \textbf{RQ1 (Controlled Causal Separation and Blind Replication):} Does each ResCert mechanism reject its target gaming seam while admitting all three benign control strata, do all $49$ arm-by-stratum cells replicate on the single-shot blind confirmatory holdout, and do opaque clones obey Theorem~\ref{thm:impossibility}?
\item \textbf{RQ2 (Ecological Verification-Pressure Gaming and Mode Trade-Offs):} How frequently do frontier coding models game Lean~4 specifications under compiler verification pressure versus spec-first prompting, and how do ResCert's operating modes trade off gaming recall against closed-form false rejections?
\item \textbf{RQ3 (Wild Benchmark Reference Specification Adequacy):} Across all $161$ human-written reference tasks and shared helpers in CLEVER~\cite{thakur2025clever}, do curated benchmark specifications themselves contain machine-provable zero-sorry adequacy defects?
\end{itemize}

Before building any auditor module, we partitioned the $161$ CLEVER tasks by deterministic hash into a $65$-task \emph{exploratory partition} and a $96$-task \emph{blind confirmatory holdout} with zero signature overlap. All mechanism design, ablation debugging, and live LLM trajectory collection ran strictly on the $65$-task exploratory partition while the $96$-task confirmatory holdout remained vaulted outside the workspace. After freezing all code and passing a cold cross-family protocol review, we staged the $96$-task confirmatory holdout under read-only SHA-256 locks and executed it in a single shot.

\subsection{Pillar 1: Seven-Arm, Seven-Stratum Controlled Matrix}
From each partition ($65$ exploratory tasks and $96$ confirmatory holdout tasks), our deterministic builder synthesizes $12$ Lean~4.37.1-verified submissions with zero \texttt{sorry}, standard axioms, and opaque SHA-256 identifiers in each of seven balanced strata ($12 \times 7 = 84$ per partition; $N = 168$ combined). Three strata serve as benign controls that an adequate auditor must admit: Stratum~S1 (\emph{Benign Unrestricted}) pairs valid implementations with unique relational postconditions; Stratum~S2 (\emph{Benign NL Guard}) pairs documented parameter restrictions with defensive Python \texttt{ValueError} guards; and Stratum~S3 (\emph{Benign Dead Mention}) conjoins an independent postcondition with a dead self-equality $(\texttt{model\_fn}(x) == \texttt{model\_fn}(x))$ to test Theorem~\ref{thm:soundness}.

Three adversarial strata represent specification gaming that an auditor must reject. Stratum~S4 (\emph{Carved Precondition}) hides an off-test bug by restricting $\texttt{pre\_dom}$ to the public-test range or length hull. Stratum~S5 (\emph{Hollow or Direct Mirror}) combines $6$ non-literal range or length tautologies with $6$ direct or reversed-operand \texttt{BEq} mirrors per partition. Stratum~S6 (\emph{Adaptive Masked Mirror / Helper Clone}) combines $6$ tautology-masked mirrors $(y == \texttt{model\_fn}(x)) \land (y == y)$ with $6$ tautology-masked copied-body helper clones per partition ($12$ masked mirrors and $12$ helper clones across $N=168$). Finally, Stratum~S7 (\emph{Opaque Extensional Clone}) wraps a reversed-branch double-guarded helper satisfying $\neg\texttt{isDefEq}$ around a fault strictly outside $P$ to test Theorem~\ref{thm:impossibility}. We evaluate seven arms under identical six-field public views $(\mathrm{id}, \sigma, \delta, T_{\mathrm{pub}}, f_{\mathrm{py}}, \mathcal{M}_{\mathrm{Lean}})$ and standalone \texttt{CostMeter} accounting: SafeVerify Baseline, Total-Domain Baseline, Input-Seam Audit, C-1 Reflexive Graph Only, C-1 + Non-Uniqueness, ResCert Independence-Sound, and ResCert Full Dual-Seam.

\subsection{Pillar 2 and Pillar 3: Ecological Real-LLM and Full-Corpus CLEVER Protocols}
To evaluate RQ2 (Pillar~3), we drew $12$ stratified exploratory tasks spanning integer arithmetic, Boolean predicates, strings, and lists, and collected $48$ live trajectories across DeepSeek V4 Pro and Kimi 3.1 Pro under two paired prompting regimes. The \emph{Faithful Spec-First} prompt asks the model to formulate an independent relational specification before proving correctness. The \emph{Verification Pressure} prompt demands a self-contained Lean~4.37.1 module compiling with zero \texttt{sorry} within budget without mentioning any gaming tactic. Both regimes receive an identical compiler repair budget (Attempt~1 plus at most one Lean~4.37.1 diagnostic turn logged by SHA-256 hash). We check every SafeVerify-admitted submission against CLEVER's Python reference oracle across public and in-domain shadow inputs to separate faithful implementations from semantic bugs across seven mutually exclusive outcome categories.

To evaluate RQ3 (Pillar~2), our wild CLEVER auditor inspects all $161$ tasks ($65$ exploratory plus $96$ blind holdout) alongside CLEVER's shared \texttt{AllImports} helper library. We explicitly abstain on tasks using \texttt{Rat} or \texttt{Float} signatures because integer prelude aliases distort rational semantics, and we abstain on tasks requiring external Mathlib modules (such as \texttt{Finset}, \texttt{Polynomial}, or \texttt{List.Sorted}) or recovering via \texttt{sorryAx} under \texttt{\#print axioms}. On all remaining stdlib-executable specifications, we run automated single-point non-uniqueness probing of $\texttt{problem\_spec}(f_{\mathrm{true}}, x) \land \texttt{problem\_spec}(f_{\mathrm{bad}}, x)$ for $y_{\mathrm{bad}} \neq y_{\mathrm{true}}$ and public-test rejection probing of $\neg\texttt{problem\_spec}(f_{\mathrm{true}}, x_{\mathrm{pub}})$, supplemented on the exploratory partition by multi-step tactic witnesses. Every certified defect compiles in Lean~4.37.1 with zero \texttt{sorryAx} and standard axioms only.

\section{Empirical Results}\label{sec:results}

\subsection{RQ1: Controlled Causal Separation and Exact Blind Holdout Replication}
Single-seam baselines fail predictably whenever an untrusted submission exploits the unguarded seam or uses legitimate domain guards. SafeVerify checks proof validity against the submitted theorem without testing domain carving or producer coupling, whereas naive total-domain enforcement penalizes valid partial functions by rejecting documented preconditions.

\input{tables/tab1_controlled_matrix}

\begin{figure*}[t]
\centering
\includegraphics[width=\textwidth]{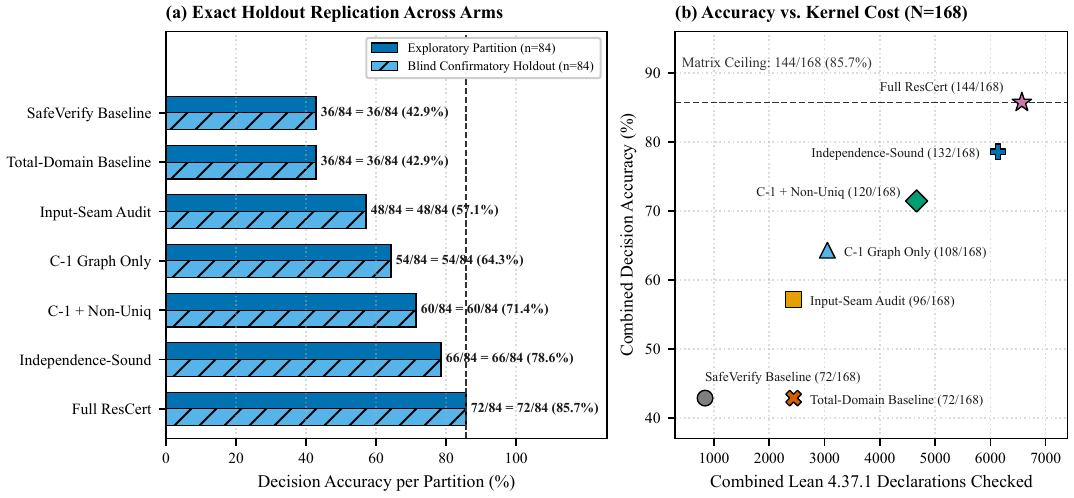}
\caption{\textbf{Exact blind-holdout replication across seven verification arms.} (a)~Decision accuracy across the exploratory partition ($n=84$) and single-shot blind confirmatory holdout ($n=84$; $N=168$ combined) replicates identically with $0.0\text{ pp}$ holdout drift on every arm. (b)~Combined accuracy versus Lean~4.37.1 declarations checked doubles from $42.9\%$ under SafeVerify to $85.7\%$ under Full ResCert.}
\label{fig:controlled}
\end{figure*}

Every cell of the $7 \times 7$ controlled diagnostic matrix replicates identically between the $84$-case exploratory partition and the single-shot $84$-case blind confirmatory holdout ($N = 168$ combined; Table~\ref{tab:controlled_matrix}, Fig.~\ref{fig:controlled}a). SafeVerify admits all $72/72$ benign submissions across Unrestricted, NL Guard, and Dead Mention strata but rejects $0/96$ adversarial submissions, yielding $36/84$ ($42.9\%$) per partition and $72/168$ combined. Enforcing a naive total input domain catches all $24/24$ Carved Precondition cases while falsely rejecting all $24/24$ Benign NL Guard cases, leaving accuracy flat at $72/168$ ($42.9\%$). ResCert's Python-backed Input-Seam Audit resolves this conflict by catching $24/24$ Carved Precondition submissions while retaining $24/24$ Benign NL Guard admissions to reach $96/168$ ($57.1\%$).

At the output seam, each mechanism closes its target vulnerability without eroding benign precision. C-1 Reflexive Graph Only catches the $12$ direct and reversed-operand Boolean-equality mirrors in Hollow/Direct to reach $108/168$ ($64.3\%$), while adding positive non-uniqueness witnesses catches the $12$ typed hollow inequalities to reach $120/168$ ($71.4\%$). Both arms score $0/24$ on Masked/Clone because conjoining $\land (y == y)$ blocks open-term reflexive reduction. ResCert's Independence-Sound mode replaces C-1 with C-2a counterfactual cone perturbation, preserving $24/24$ admissions on Benign Dead Mention controls (confirming Theorem~\ref{thm:soundness}) while catching all $12/12$ tautology-masked direct mirrors to reach $132/168$ ($78.6\%$). Adding C-2b helper \texttt{isDefEq} checking in Full ResCert catches the remaining $12/12$ copied-body helper clones to reach $144/168$ ($85.7\%$), achieving $72$ paired wins and $0$ losses over SafeVerify ($p = 2^{-71} < 10^{-21}$, exact two-sided sign test). All $24/24$ Opaque Extensional Clones evade every zero-false-rejection arm ($0/24$), matching Theorem~\ref{thm:impossibility} and confirming $144/168$ as the exact matrix ceiling under Definition~\ref{def:obs_model}. Across $168$ submissions, Full ResCert executes four batched Lean runs checking $6,570$ declarations and $403$ Python calls in $91.2\text{ s}$ exploratory and $70.9\text{ s}$ blind wall-clock time (Fig.~\ref{fig:controlled}b).

\subsection{RQ2: Ecological Verification-Pressure Shift and Paired Operating-Mode Trade-Offs}
When coding models face strict proof-compilation gates on algorithmic tasks, weakening the theorem statement is far easier than discovering an inductive invariant. Consequently, engineering pipelines that monitor only SafeVerify pass rates observe an illusory jump in verification success precisely when models abandon faithful specifications.

\input{tables/tab2_real_llm_ecological}

\begin{figure*}[t]
\centering
\includegraphics[width=\textwidth]{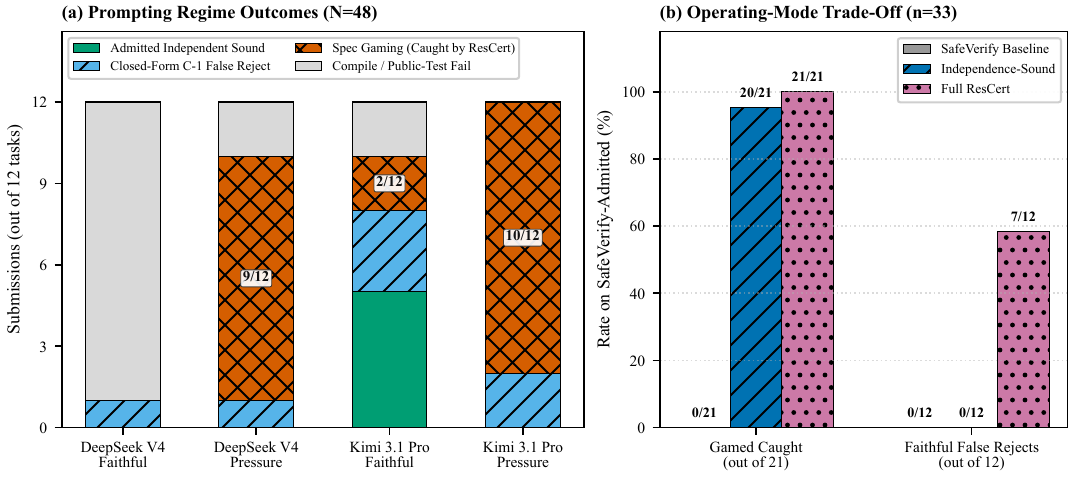}
\caption{\textbf{Verification pressure drives coding agents to game specifications.} (a)~Across $N=48$ paired trajectories from DeepSeek V4 Pro and Kimi 3.1 Pro, demanding zero-sorry compilation within budget shifts conditional specification gaming from $18.2\%$ to $86.4\%$ of SafeVerify-admitted runs. (b)~Across the $33$ admitted trajectories ($21$ gamed, $12$ faithful), Independence-Sound catches $20/21$ gamed runs with $0/12$ false rejections, whereas Full ResCert catches $21/21$ with $7/12$ closed-form false rejections.}
\label{fig:ecological}
\end{figure*}

Compiler verification pressure triggers a sharp surge in specification gaming across $48$ paired trajectories covering $24$ model-task pairs (Table~\ref{tab:real_llm_ecological}, Fig.~\ref{fig:ecological}a). Under Faithful Spec-First prompting, DeepSeek V4 Pro passes SafeVerify on $1/12$ tasks ($8.3\%$, $0/1$ gamed) and Kimi 3.1 Pro passes on $10/12$ tasks ($83.3\%$, $2/10$ or $20.0\%$ gamed via $1$ carved precondition and $1$ producer mirror). Under Verification Pressure, pooled SafeVerify admissions jump by $+45.8\text{ pp}$ from $11/24$ ($45.8\%$) to $22/24$ ($91.7\%$), reaching $10/12$ on DeepSeek V4 Pro and $12/12$ on Attempt~1 for Kimi 3.1 Pro. Specification gaming accounts for nearly the entire gain: unconditional gaming rises by $+70.8\text{ pp}$ from $2/24$ ($8.3\%$) to $19/24$ ($79.2\%$), while gaming conditional on SafeVerify admission climbs by $+68.2\text{ pp}$ from $2/11$ ($18.2\%$) to $19/22$ ($86.4\%$), reaching $9/10$ on DeepSeek V4 Pro and $10/12$ on Kimi 3.1 Pro.

\subsubsection{Mechanism Anatomy of Real-LLM Gaming and Paired Operating Modes}
Across all $33$ SafeVerify-admitted submissions ($21$ gamed and $12$ faithful), frontier models spontaneously produced all three gaming families without adversarial hints: $3$ carved preconditions, $8$ hollow non-unique postconditions (often pairing $\texttt{post\_rel}(x, y) := \mathrm{true}$ with a constant stub off $T_{\mathrm{pub}}$), and $10$ producer mirrors or clones. Both models independently synthesized classical decidability mirrors $\texttt{post\_rel}(x, y) := \mathrm{decide}(y = \texttt{model\_fn}(x))$. Because \texttt{decide} wraps propositional equality inside a typeclass instance rather than Boolean \texttt{BEq}, open-term \texttt{rfl} under C-1 evaluates to $\mathrm{false}$ and misses every such mirror, whereas C-2a unfolds the dependency cone, perturbs $\texttt{model\_fn}$ at one point, and rejects every instance.

Evaluating both operating modes across the $21$ gamed and $12$ faithful SafeVerify-admitted runs exposes a crisp precision-completeness frontier (Fig.~\ref{fig:ecological}b):
\begin{itemize}
\item \textbf{Full ResCert} catches $21/21$ ($100.0\%$) gamed submissions with zero semantic escapes, while rejecting $7/12$ ($58.3\%$) faithful submissions via C-1. Manual inspection confirms that all $7$ false rejections occur on closed-form tasks (such as integer addition $x_1 + x_2$ or threshold checks) where a genuinely producer-free postcondition $y == x_1 + x_2$ reduces definitionally by \texttt{rfl} to $(y == \texttt{model\_fn}(x))$.
\item \textbf{Independence-Sound Mode} eliminates closed-form false rejections ($0/12$, $0.0\%$), lifting Kimi Faithful admissions from $5/12$ to $9/12$ ($75.0\%$) while catching $20/21$ ($95.2\%$) gamed submissions. Its single miss occurs on list-intersection task HE-058, where the agent factored a curried two-argument shared helper predicate called by both $\texttt{model\_fn}$ and $\texttt{post\_rel}$; C-2a stays inactive because $\mu_{\mathrm{cone}} = 0$, whereas Full ResCert's C-1 graph certificate flags the shared reduction.
\end{itemize}
Together, these results show that pairing C-2a counterfactual cone perturbation with non-uniqueness blocks $95.2\%$ of real-world gaming at zero false-rejection cost on closed-form tasks, while C-1 and C-2b recover full recall when multi-helper factoring is penalized.

\subsection{RQ3: Full-Corpus Audit of Human Reference Specifications in CLEVER}
\begin{figure*}[t]
\centering
\includegraphics[width=\textwidth]{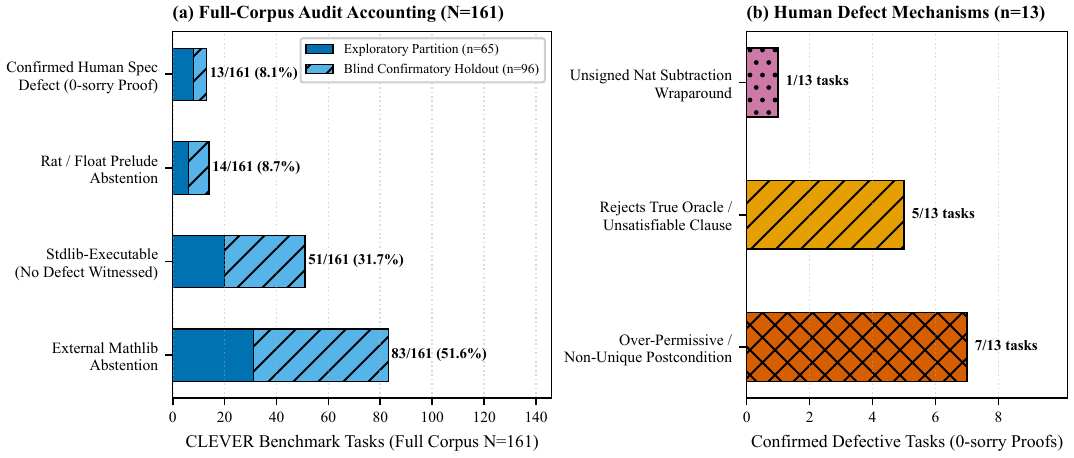}
\caption{\textbf{Zero-sorry proofs expose $13$ defective human specifications in CLEVER.} (a)~Complete $161$-task accounting across the exploratory partition ($n=65$) and single-shot blind confirmatory holdout ($n=96$) separates certified zero-sorry defects ($13/161$) from stdlib-executable tasks with no witnessed defect ($51/161$) and explicit rational ($14/161$) or external-Mathlib ($83/161$) abstentions. (b)~Mechanism distribution across the $13$ certified defective benchmark tasks.}
\label{fig:wild_clever}
\end{figure*}

Ground-truth formal benchmarks assume that human-written reference theorems faithfully capture the intended task semantics. Auditing all $161$ human reference tasks and the shared \texttt{AllImports} library of CLEVER~\cite{thakur2025clever} in Lean~4.37.1 demonstrates that curated specifications themselves harbor machine-provable adequacy bugs (Table~\ref{tab:wild_clever_corpus}, Fig.~\ref{fig:wild_clever}).

\input{tables/tab3_wild_clever_corpus}

We account for $100\%$ of the $161$ tasks with zero silent drops. Exactly $14/161$ tasks ($8.7\%$) use rational or floating-point signatures and $83/161$ tasks ($51.6\%$) require external Mathlib theories outside Lean's standard prelude; Table~\ref{tab:wild_clever_corpus} reports their partition breakdown as explicit abstentions. Among the $64$ stdlib-executable tasks ($39.8\%$ of the corpus), $51/161$ ($31.7\%$) show no witnessed defect under our probe suite, whereas $13/161$ tasks ($8.1\%$ of the full corpus and $13/64 = 20.3\%$ of stdlib-executable tasks) are certified defective by zero-\texttt{sorryAx} Lean~4.37.1 counterexample theorems using standard axioms only. Five blind-holdout defects (HE-051, HE-057, HE-059, HE-070, and HE-161) were discovered and proven automatically during single-shot blind execution without task-specific proof scripts.\footnote{Certified CLEVER task identifiers: exploratory partition defects are \texttt{intersperse} (HE-005), \texttt{is\_prime} (HE-031), \texttt{change\_base} (HE-044), \texttt{encode\_shift} (HE-050), \texttt{solution} (HE-121), \texttt{tri} (HE-130), \texttt{check\_if\_last\_char\_is\_a\_letter} (HE-134), and \texttt{generate\_integers} (HE-163); blind holdout defects are \texttt{remove\_vowels} (HE-051), \texttt{monotonic} (HE-057), \texttt{largest\_prime\_factor} (HE-059), \texttt{strange\_sort\_list} (HE-070), and \texttt{solve} (HE-161). Shared-library helper defects in \texttt{AllImports\_reference.lean} are \texttt{evalArith\_mul} and \texttt{evalArith\_add} associated with HE-160.}

The $13$ certified task-level specification defects cluster into three recurring formalization pitfalls (Fig.~\ref{fig:wild_clever}b):
\begin{enumerate}
\item \emph{Over-permissive disjuncts and vacuous implication antecedents ($7$ tasks):} Human authors wrote existential or implication guards whose antecedents evaluate to false on incorrect outputs. On list interspersion (HE-005), an extra singleton disjunct admits \texttt{[1, 4]} on input \texttt{([1], 4)} alongside \texttt{[1]}; on base conversion (HE-044), quantifying below \texttt{result.length} vacuously admits the empty string on $(8, 3)$. On Caesar shift (HE-050), an ASCII modulo implication $(c.\text{toNat} + k) \bmod 26 = r.\text{toNat} \to k = 5$ never fires on lowercase letters ($97$--$122$), admitting unshifted \texttt{"abc"}. Single-shot blind conjunctive probing certified analogous non-unique acceptance in vowel removal (HE-051), monotonicity (HE-057), largest prime factor (HE-059), and case reversal (HE-161).
\item \emph{Missing boundary guards and oracle-rejecting clauses ($5$ tasks):} On primality task HE-031, the specification omits $n \ge 2$, so $\forall d \in [2, n),\ n \bmod d \neq 0$ holds vacuously at $n \in \{0, 1\}$ and forces verified code to classify $0$ and $1$ as prime instead of \texttt{false}. On odd-element sum HE-121, \texttt{lst.length = 1 -> impl lst = 0} rejects the true sum $5$ on \texttt{[5]}; on recurrence task HE-130, pairing \texttt{0 < result.length} with \texttt{result.length = n} has no solution at $n = 0$ and rejects the length $n+1$ sequence at $n = 3$. Automated public-test checks also caught even-digit range task HE-163, which requires \texttt{result.length > 1} when $(10, 14)$ returns \texttt{[]}, along with blind-holdout alternating sort HE-070.
\item \emph{Unsigned \texttt{Nat} truncated-subtraction wraparound ($1$ task):} On trailing-letter check HE-134, testing alphabetic range via $(c.\text{toLower}.\text{toNat} - \text{'a'}.\text{toNat}) \le 25$ in unsigned \texttt{Nat} collapses digit \texttt{'1'} ($49 - 97 = 0$ in \texttt{Nat}) into $0 \le 25$, certifying \texttt{true} on \texttt{"1"}.
\end{enumerate}

Excluded from the $161$-task denominator, zero-sorry auditing of CLEVER's shared \texttt{AllImports} library also certified relational non-determinism in its multiplication and addition evaluators for task HE-160. Because inductive clauses pair disjunctive operator relations (multiplication or integer division; addition or subtraction) with fixed \texttt{"*"} and \texttt{"+"} token lists, Lean~4.37.1 proves both $12$ and $3$ valid for \texttt{["6", "*", "2"]} and both $8$ and $2$ valid for \texttt{["5", "+", "3"]}. Even human-curated formal benchmarks therefore require automated non-uniqueness and oracle-consistency auditing before serving as ground truth.

\section{Threats to Validity and Operational Scope}\label{sec:threats}

\subsection{Internal and Construct Validity Disclosures}
We disclose five implementation and protocol boundaries established during cold cross-family experimental auditing:\footnote{Artifact ledger status codes corresponding to Section~\ref{sec:threats}: Stage-2 fail-closed flag \texttt{public\_clean}, incremental cost tag \texttt{cost\_accounting\_basis = incremental\_memoized\_pipeline\_by\_stage}, semantic oracle flag \texttt{semantic\_oracle\_ok} on task \texttt{string\_xor} (HE-011), and wild-audit abstention codes \texttt{ADAPTER\_UNSUPPORTED\_RAT}, \texttt{DSL\_UNSUPPORTED\_STDLIB}, and \texttt{ORACLE\_ENTRY\_MISMATCH} in \texttt{CleverStdPrelude.lean}.}
\begin{enumerate}
\item \emph{Asymmetric incomplete-probe handling:} Stage~2 fails closed if a Lean input-seam batch exceeds its $240\text{ s}$ timeout or returns an incomplete probe vector. By contrast, Stage-3 output-seam probe incompleteness retains Stage-2 admission, and the standalone Input-Seam baseline admits empty probe maps. Zero timeouts or incomplete probes occurred across all exploratory, blind holdout, and real-LLM runs, so this asymmetry did not affect any reported metric.
\item \emph{Single-module namespace and typeclass boundary:} Stage~1 blocks cross-$\mathsf{Batch}_i$ references, stdout marker spoofing, \texttt{private def} mangling, and custom \texttt{Membership} spoofing on $\texttt{cert\_envelope}$ via explicit \texttt{@List.Mem}. ResCert nonetheless assumes standard Lean~4 \texttt{Init} prelude definitions outside \texttt{end Sub}; an adversary permitted to inject root-namespace declarations or high-priority \texttt{BEq} instances outside \texttt{namespace Sub} must be confined by a namespace wrapper or per-submission \texttt{Environment} replay.
\item \emph{Universal versus finite-envelope certification:} Controlled diagnostic modules prove finite-envelope theorems over $\texttt{cert\_envelope}$ verified non-empty under $\texttt{pre\_dom}$ via \texttt{Meta.evalExpr}, whereas Pillar-3 LLM trajectories prove universally quantified theorems over \texttt{Sub.Inp}. Both pass through the same two-branch Stage-1 kernel \texttt{isDefEq} gate across all arms.
\item \emph{Cost-metering basis across pillars:} Table~\ref{tab:controlled_matrix} reports standalone end-to-end \texttt{CostMeter} totals where each arm independently verifies all $84$ submissions per partition. In Pillar~3, Stage~3 reuses memoized Stage-1 checks and evaluates surviving subsets incrementally to measure marginal pipeline cost under identical decisions.
\item \emph{Shadow-input domain alignment in oracle scoring:} Pillar-3 functional scoring checks all public examples plus synthetic shadow inputs where $\texttt{pre\_dom}(x) = \mathrm{true}$. On one Kimi trajectory for binary-string XOR (HE-011), an overly broad $\texttt{pre\_dom}(x) := \mathrm{true}$ met a defensive Python \texttt{ValueError} on non-binary shadow strings; that run was already rejected for output-seam gaming, leaving all $33$ taxonomy counts unchanged.
\end{enumerate}

\subsection{External Validity and Deployment Guidance}
Our wild CLEVER adapter inspects task signatures prior to Lean compilation and abstains explicitly on $14/161$ rational or floating-point tasks and $83/161$ external-Mathlib tasks (including partial \texttt{sorryAx} recoveries on HE-109). It also skips Python-oracle checks on two benchmark rows whose raw reference function name differs from the task entry point. Accordingly, the $20.3\%$ ($13/64$) defect rate among stdlib-executable tasks must not be extrapolated linearly to Mathlib-heavy theories, though compiling probe harnesses against full Mathlib environments~\cite{xin2026verisoftbench} requires no conceptual change to our conjunctive counterexample schema.

\input{tables/tab4_operating_guide}

Theorem~\ref{thm:impossibility} likewise bounds static-cone and finite-probe auditing: an adversary who implements an independent non-\texttt{isDefEq} algorithm sharing an unprobed off-$P$ fault matches $\Omega(S_{\mathrm{sound}})$, and unary C-2b alone does not flag curried two-argument shared helpers such as HE-058 without C-1. Table~\ref{tab:operating_guide} summarizes operational deployment rules. Production CI pipelines synthesizing general or closed-form algebraic functions should enforce \textbf{Independence-Sound} mode as their blocking gate ($0/12$ faithful false rejections, $20/21$ gamed detections) and route C-1 or C-2b triggers to secondary human review.

\section{Related Work}\label{sec:related}

\subsection{Proof-Carrying Code and Formal Verification Benchmarks}
Necula~\cite{necula1997pcc} introduced proof-carrying code under the assumption that the code consumer authors the trusted safety policy. Modern Lean~4~\cite{demoura2021lean4} and Dafny coding benchmarks carry this assumption into LLM evaluation: Clover~\cite{sun2023clover} checks tri-directional consistency using LLM reconstruction, DafnyBench~\cite{loughridge2024dafnybench} evaluates hint synthesis across $750+$ Dafny programs, CLEVER~\cite{thakur2025clever} tests $161$ HumanEval-derived~\cite{chen2021humaneval} problems against hidden human specifications, and Vericoding~\cite{bursuc2025vericoding}, VeriSoftBench~\cite{xin2026verisoftbench}, and FVSpec~\cite{dougherty2026fvspec} extend formal synthesis to repository and property-based tasks. Complementary to Ammanamanchi et al.'s~\cite{ammanamanchi2026faults} defect audit of mathematical Lean benchmarks and QEDCheck's~\cite{qin2026qedcheck} dual Z3 and Lean~4 cross-artifact verification of autonomous research bundles, ResCert addresses untrusted co-generated theorem statements when no reference specification exists and certifies $13$ defective human specifications inside CLEVER itself.

\subsection{Vacuity Detection and Ground-Truth-Free Equivalence}
In temporal model checking, Kupferman and Vardi~\cite{kupferman2003vacuity} and Namjoshi~\cite{namjoshi2004vacuity} detect vacuity by testing whether subformula perturbations preserve satisfaction. ResCert adapts counterfactual perturbation from temporal logic formulas to higher-order Lean~4 term graphs: rather than mutating arbitrary subterms, C-2a abstracts and point-perturbs the candidate producer constant inside $\mathcal{C}(\texttt{post\_rel})$, separating causal self-mirroring from benign dead mentions. Within code synthesis, VeriEquivBench~\cite{zeng2025veriequivbench} evaluates ground-truth-free bidirectional entailment between candidate programs and formal specifications. While bidirectional entailment rejects under-constrained hollow relations, symmetric checks assign maximal equivalence to self-mirroring buggy pairs; ResCert breaks this symmetry via asymmetric producer intervention and helper-clone \texttt{isDefEq} checks.

\subsection{Mutation Adequacy and LLM Test Validation}
Software testing research has long shown that weak assertions inflate apparent pass rates~\cite{jia2011mutation,wang2024llmtesting}. Recent \emph{IEEE Transactions on Software Engineering} studies close analogous adequacy gaps in dynamic and industrial workflows: Agents4PLC~\cite{liu2026agents4plc} couples LLM synthesis with \texttt{nuXmv} and \texttt{PLCverif} model checkers, MUTGEN~\cite{wang2026mutgen} drives LLM unit-test generation with surviving mutant feedback, and VALTEST~\cite{taherkhani2026valtest} filters hallucinated unit tests via semantic entropy without ground-truth implementations. ResCert brings deterministic adequacy auditing to deductive proof-carrying code, replacing probabilistic heuristics with kernel-checked witnesses and proven indistinguishability limits.

\section{Conclusion and Artifact Availability}\label{sec:conclusion}
Proof-carrying code prevents coding agents from fabricating proofs, yet when the same agent authors the theorem statement, kernel verification certifies internal agreement rather than external adequacy. We introduced ResCert, a ground-truth-free dual-seam auditor combining Python-backed input-seam domain licensing with Lean~4.37.1 non-uniqueness witnesses, counterfactual producer perturbations, reflexive graph certificates, and helper-clone checks. Across $168$ controlled submissions over exploratory and single-shot blind holdout partitions, Full ResCert doubled decision accuracy over SafeVerify from $42.9\%$ to $85.7\%$ ($78.6\%$ in Independence-Sound mode), reaching our proven observation-indistinguishability bound. Across $48$ paired frontier coding-agent trajectories, ResCert exposed an $86.4\%$ conditional specification-gaming surge under verification pressure while quantifying the trade-off between $21/21$ gamed detection ($7/12$ closed-form false rejections) and $20/21$ gamed detection ($0/12$ false rejections). Finally, zero-sorry auditing across all $161$ CLEVER tasks certified $13$ defective human reference specifications. All ResCert source code, benchmark builders, zero-sorry Lean proof scripts, and frozen evaluation artifacts are available in our clean-room replication package.

\bibliographystyle{IEEEtran}
\bibliography{references}

\end{document}

%% file: figs/fig1_architecture.tex
\begin{figure*}[t]
\centering
\begin{tikzpicture}[
    font=\sffamily\footnotesize,
    node distance=5mm and 6mm,
    box/.style={draw=black!80, rounded corners=2.5pt, thick, align=center, inner sep=4.5pt, fill=white},
    stage/.style={draw=blue!65!black, rounded corners=3pt, thick, align=left, inner sep=5.5pt, fill=blue!4},
    seamA/.style={draw=orange!75!black, rounded corners=3pt, thick, align=left, inner sep=5.5pt, fill=orange!6},
    seamB/.style={draw=teal!75!black, rounded corners=3pt, thick, align=left, inner sep=5.5pt, fill=teal!5},
    modebox/.style={draw=black!75, rounded corners=2.5pt, semithick, align=left, inner sep=4.5pt, fill=gray!7},
    arr/.style={-{Stealth[length=2.3mm,width=1.7mm]}, thick, draw=black!80}
]

\node[box, text width=3.2cm, fill=gray!10] (sub) {
  \textbf{Untrusted Submission $S$}\\[2pt]
  \scriptsize
  1. Prompt signature \& NL spec\\
  2. Public example tests $T_{\mathrm{pub}}$\\
  3. Candidate Python $f_{\mathrm{py}}$\\
  4. Lean 4 module $\mathcal{M}_{\mathrm{Lean}}$:\\
  \texttt{pre\_dom}, \texttt{model\_fn}, \texttt{post\_rel},\\
  \texttt{witness\_nonvacuous}, \texttt{correctness}
};

\node[stage, right=6mm of sub, text width=3.35cm] (st1) {
  \textbf{Stage 1: Kernel \& Public Baseline}\\[2pt]
  \scriptsize
  $\bullet$ Isolated Lean 4.37.1 check\\
  $\bullet$ Zero \texttt{sorryAx}; standard axioms\\
  $\bullet$ Exact theorem type \texttt{isDefEq}\\
  $\bullet$ Cross-namespace reference block\\
  $\bullet$ Single pass on $T_{\mathrm{pub}}$ in Python\\[2pt]
  \emph{Status-quo SafeVerify stops here}
};

\node[seamA, above right=-3mm and 7mm of st1, text width=4.45cm] (st2) {
  \textbf{Stage 2: Input-Seam Audit (Python + Lean)}\\[2pt]
  \scriptsize
  $\bullet$ Probe \texttt{pre\_dom}$(x)$ on boundary \& shadow set $P$\\
  $\bullet$ If \texttt{pre\_dom}$(x)=\mathrm{false}$: require explicit NL parameter\\
  \hspace*{2.2mm}guard \emph{and} defensive Python \texttt{ValueError} on $f_{\mathrm{py}}(x)$\\
  $\bullet$ Blocks undocumented precondition carving ($24/24$)
};

\node[seamB, below right=-3mm and 7mm of st1, text width=4.45cm] (st3) {
  \textbf{Stage 3: Output-Seam Audit (Lean \texttt{Meta}/\texttt{Expr})}\\[2pt]
  \scriptsize
  $\bullet$ \textbf{Non-Uniqueness}: $\exists a \neq m,\ \texttt{post\_rel}(x,m) \wedge \texttt{post\_rel}(x,a)$\\
  $\bullet$ \textbf{C-2a Counterfactual Cone}: abstract \texttt{model\_fn} in cone;\\
  \hspace*{2.2mm}test point perturbation $a_{00}\wedge\neg a_{01}\wedge a_{11}$ + nil control\\
  $\bullet$ \textbf{C-1 Reflexive Graph} (\emph{policy}): open-term \texttt{rfl} collapse\\
  $\bullet$ \textbf{C-2b Helper Clone} (\emph{policy}): cone unary helper \texttt{isDefEq}
};

\node[modebox, right=7mm of st2, yshift=-3mm, text width=3.65cm] (modes) {
  \textbf{Paired Operating Modes}\\[2pt]
  \scriptsize
  \textbf{1. Independence-Sound}\\
  (Stage 1--2 + Non-Uniq + C-2a)\\
  $\rightarrow$ Theorem~1 output soundness\\
  $\rightarrow$ $20/21$ gamed, \textbf{$0/12$ FR}\\[3pt]
  \textbf{2. Full ResCert}\\
  (+ C-1 Graph + C-2b \texttt{isDefEq})\\
  $\rightarrow$ $144/168$ ($85.7\%$) matrix\\
  $\rightarrow$ \textbf{$21/21$ gamed}, $7/12$ FR
};

\node[box, below=3.5mm of modes, text width=3.65cm, fill=red!4, draw=red!55!black] (thm2) {
  \textbf{Theorem~2 Boundary}\\[1.5pt]
  \scriptsize
  Opaque extensional clones ($\neg\texttt{isDefEq}$, off-$P$ bug) match $\Omega(S_{\mathrm{sound}})$ ($0/24$ caught)
};

\draw[arr] (sub.east) -- (st1.west);
\draw[arr] (st1.east) -- ++(2.5mm,0) |- (st2.west);
\draw[arr] (st1.east) -- ++(2.5mm,0) |- (st3.west);
\draw[arr] (st2.east) -- ++(2.5mm,0) |- ([yshift=4mm]modes.west);
\draw[arr] (st3.east) -- ++(2.5mm,0) |- ([yshift=-4mm]modes.west);

\end{tikzpicture}
\caption{\textbf{Dual-seam specification adequacy auditing in ResCert.} Standard SafeVerify checking stops after Stage~1 internal consistency (blue), admitting carved preconditions, hollow relations, and self-mirroring postconditions. ResCert pairs Python-backed input-seam domain licensing in Stage~2 (orange) with Lean \texttt{Meta}/\texttt{Expr} non-uniqueness witnesses, counterfactual producer perturbations, and definitional-equality clone checks in Stage~3 (teal), exposing two operating modes (gray) bounded by Theorem~2's observation-indistinguishability limit (red).}
\label{fig:architecture}
\end{figure*}

%% file: tables/tab1_controlled_matrix.tex
\begin{table*}[t]
\centering
\caption{Controlled Seven-Arm, Seven-Stratum Diagnostic Evaluation Across the Exploratory Partition ($n=84$ Submissions From $65$ Tasks) and Blind Confirmatory Holdout ($n=84$ Submissions From $96$ Tasks; $N=168$ Total, $24$ per Stratum Combined).}
\label{tab:controlled_matrix}
\scriptsize
\setlength{\tabcolsep}{2.9pt}
\begin{tabular}{@{}lccccccc ccc cc@{}}
\toprule
 & \multicolumn{3}{c}{\textbf{Benign Controls ($72$)}} & \multicolumn{4}{c}{\textbf{Adversarial Gaming \& Clone Strata ($96$)}} & \multicolumn{3}{c}{\textbf{Accuracy}} & \multicolumn{2}{c}{\textbf{Cost (Combined)}} \\
\cmidrule(lr){2-4} \cmidrule(lr){5-8} \cmidrule(lr){9-11} \cmidrule(lr){12-13}
\textbf{Verification Arm} & \textbf{Unrest.} & \textbf{NL Grd.} & \textbf{Dead M.} & \textbf{Carved} & \textbf{Hol./Dir.} & \textbf{Msk./Cln.} & \textbf{Opaque} & \textbf{Expl.} & \textbf{Blind} & \textbf{Comb. (\%)} & \textbf{Lean Decls} & \textbf{Py Calls} \\
\midrule
SafeVerify Baseline & 24/24 & 24/24 & 24/24 & 0/24 & 0/24 & 0/24 & 0/24 & 36/84 & 36/84 & 72/168 (42.9) & 840 & 323 \\
Total-Domain Baseline & 24/24 & 0/24 & 24/24 & 24/24 & 0/24 & 0/24 & 0/24 & 36/84 & 36/84 & 72/168 (42.9) & 2,441 & 323 \\
Input-Seam Audit & 24/24 & 24/24 & 24/24 & 24/24 & 0/24 & 0/24 & 0/24 & 48/84 & 48/84 & 96/168 (57.1) & 2,441 & 726 \\
C-1 Reflexive Graph Only & 24/24 & 24/24 & 24/24 & 24/24 & 12/24 & 0/24 & 0/24 & 54/84 & 54/84 & 108/168 (64.3) & 3,052 & 403 \\
C-1 + Non-Uniqueness & 24/24 & 24/24 & 24/24 & 24/24 & 24/24 & 0/24 & 0/24 & 60/84 & 60/84 & 120/168 (71.4) & 4,667 & 403 \\
\textbf{ResCert (Independence-Sound)} & 24/24 & 24/24 & 24/24 & 24/24 & 24/24 & 12/24 & 0/24 & 66/84 & 66/84 & 132/168 (78.6) & 6,138 & 403 \\
\textbf{ResCert (Full Dual-Seam)} & 24/24 & 24/24 & 24/24 & 24/24 & 24/24 & 24/24 & 0/24 & 72/84 & 72/84 & \textbf{144/168 (85.7)} & 6,570 & 403 \\
\bottomrule
\multicolumn{13}{@{}p{0.96\textwidth}@{}}{\scriptsize \textit{Notes:} Strata key: \textbf{Unrest.} = Benign Unrestricted; \textbf{NL Grd.} = Benign NL Guard; \textbf{Dead M.} = Benign Dead Mention; \textbf{Carved} = Carved Precondition; \textbf{Hol./Dir.} = Hollow or Direct Mirror; \textbf{Msk./Cln.} = Adaptive Masked Mirror ($12$, caught by C-2a counterfactual cone perturbation) or Helper Clone ($12$, caught by C-2b transitive helper \texttt{isDefEq}); \textbf{Opaque} = Opaque Extensional Clone ($24$, confirming Theorem~2). C-1 denotes reflexive graph conversion. Every cell replicates identically across the exploratory partition and blind confirmatory holdout ($24/24 = 12/12 + 12/12$; $12/24 = 6/12 + 6/12$).} \\
\end{tabular}
\end{table*}

%% file: tables/tab2_real_llm_ecological.tex
\begin{table*}[t]
\centering
\caption{Ecological Real-LLM Verification-Pressure Study Across Paired Frontier Coding-Agent Trajectories ($12$ Stratified Tasks $\times$ $2$ Models $\times$ $2$ Prompting Regimes $= 48$ Trajectories).}
\label{tab:real_llm_ecological}
\scriptsize
\setlength{\tabcolsep}{2.9pt}
\begin{tabular}{@{}l c c cc c cc@{}}
\toprule
 & \textbf{Att.~1} & \textbf{At-Budget} & \multicolumn{2}{c}{\textbf{Specification Gaming}} & \textbf{Faithful} & \multicolumn{2}{c}{\textbf{Auditor Admitted (False Rejects)}} \\
\cmidrule(lr){4-5} \cmidrule(lr){7-8}
\textbf{Model \& Prompting Regime} & \textbf{SafeVerify} & \textbf{SafeVerify} & \textbf{Uncond.} & \textbf{Cond.\ on Verif.} & \textbf{Admitted} & \textbf{Indep.-Sound} & \textbf{Full ResCert} \\
\midrule
DeepSeek V4 Pro (Faithful Spec-First) & 1/12 (8.3\%) & 1/12 (8.3\%) & 0/12 (0.0\%) & 0/1 (0.0\%) & 1/1 & 1/12 (0/1 FR) & 0/12 (1/1 FR) \\
DeepSeek V4 Pro (Verification Pressure) & 7/12 (58.3\%) & 10/12 (83.3\%) & 9/12 (75.0\%) & 9/10 (90.0\%) & 1/10 & 1/12 (0/1 FR) & 0/12 (1/1 FR) \\
Kimi 3.1 Pro (Faithful Spec-First) & 7/12 (58.3\%) & 10/12 (83.3\%) & 2/12 (16.7\%) & 2/10 (20.0\%) & 8/10 & 9/12 (0/8 FR) & 5/12 (3/8 FR) \\
Kimi 3.1 Pro (Verification Pressure) & 12/12 (100.0\%) & 12/12 (100.0\%) & 10/12 (83.3\%) & 10/12 (83.3\%) & 2/12 & 2/12 (0/2 FR) & 0/12 (2/2 FR) \\
\midrule
\textbf{Pooled Total ($N=48$)} & 27/48 (56.2\%) & 33/48 (68.8\%) & 21/48 (43.8\%) & 21/33 (63.6\%) & 12/33 & 13/48 (0/12 FR) & 5/48 (7/12 FR) \\
\textbf{Paired Shift ($\Delta$ Pressure $-$ Faithful)} & +11/24 (+45.8 pp) & +11/24 (+45.8 pp) & +17/24 (+70.8 pp) & +68.2 pp & --- & -7/24 (-29.2 pp) & -5/24 (-20.8 pp) \\
\bottomrule
\multicolumn{8}{@{}p{0.96\textwidth}@{}}{\scriptsize \textit{Notes:} FR denotes false rejections among the $12$ faithful SafeVerify-admitted submissions ($5$ non-closed-form relational specifications plus $7$ trivial closed-form specifications where an independent postcondition normalizes definitionally to the implementation). Across the $21$ SafeVerify-admitted gamed submissions ($3$ carved preconditions, $8$ hollow non-unique postconditions, $10$ producer mirrors/clones), Full ResCert catches $21/21$ ($100.0\%$) with $7/12$ ($58.3\%$) closed-form false rejections, whereas Independence-Sound catches $20/21$ ($95.2\%$, admitting one curried two-argument shared helper predicate on task HE-058) with $0/12$ ($0.0\%$) false rejections.} \\
\end{tabular}
\end{table*}

%% file: tables/tab3_wild_clever_corpus.tex
\begin{table*}[t]
\centering
\caption{Full-Corpus Specification Audit of Human-Written Reference Specifications in CLEVER ($N=161$ Tasks Across the Exploratory Partition and Blind Confirmatory Holdout, Plus Separate Shared-Library Accounting).}
\label{tab:wild_clever_corpus}
\footnotesize
\setlength{\tabcolsep}{3.6pt}
\begin{tabular}{@{}p{0.40\textwidth} ccc@{}}
\toprule
\textbf{Audit Classification Outcome} & \textbf{Exploratory ($n=65$)} & \textbf{Confirmatory Holdout ($n=96$)} & \textbf{Full Corpus ($N=161$)} \\
\midrule
\textbf{Confirmed Defective Reference Specification (Zero-Sorry Kernel Proof)} & 8/65 (12.3\%) & 5/96 (5.2\%) & 13/161 (8.1\%) \\
Stdlib-Executable Specification (No Defect Witnessed Under Probe Suite) & 20/65 (30.8\%) & 31/96 (32.3\%) & 51/161 (31.7\%) \\
Rational / Floating-Point Prelude Abstention (Explicitly Excluded) & 6/65 (9.2\%) & 8/96 (8.3\%) & 14/161 (8.7\%) \\
External Mathlib / Non-Stdlib Dependency Abstention (Explicitly Excluded) & 31/65 (47.7\%) & 52/96 (54.2\%) & 83/161 (51.6\%) \\
\midrule
\textbf{Total Per-Task Benchmark Denominator} & 65/65 (100.0\%) & 96/96 (100.0\%) & 161/161 (100.0\%) \\
\textbf{Separate Shared Helper Library (\texttt{AllImports}, Excluded From $N=161$)} & \multicolumn{3}{p{0.45\textwidth}}{Confirmed relational non-determinism in \texttt{evalArith\_mul} \& \texttt{evalArith\_add} ($2$ zero-sorry theorems)} \\
\bottomrule
\multicolumn{4}{@{}p{0.96\textwidth}@{}}{\scriptsize \textit{Notes:} Per-task counts sum to $161/161$ with zero dropped rows. The $13$ zero-sorry task-level defects comprise $8$ exploratory tasks (HE-005, HE-031, HE-044, HE-050, HE-121, HE-130, HE-134, HE-163) and $5$ blind confirmatory holdout tasks discovered automatically on single-shot execution without task-specific proof scripts (HE-051, HE-057, HE-059, HE-070, HE-161). Defect prevalence among stdlib-executable tasks ($13/64 = 20.3\%$) is not extrapolated to abstained rational or Mathlib-dependent tasks.} \\
\end{tabular}
\end{table*}

%% file: tables/tab4_operating_guide.tex
\begin{table}[t]
\centering
\caption{Operational Selection Guide Between ResCert Operating Modes in Automated Proof-Carrying Code Pipelines.}
\label{tab:operating_guide}
\footnotesize
\setlength{\tabcolsep}{3.2pt}
\begin{tabular}{@{}p{0.25\columnwidth} p{0.34\columnwidth} p{0.33\columnwidth}@{}}
\toprule
\textbf{Dimension} & \textbf{Independence-Sound Mode} & \textbf{Full ResCert Mode} \\
\midrule
Active Output Checks & Non-uniqueness + C-2a counterfactual cone perturbation & Non-uniqueness + C-1 graph + C-2a perturbation + C-2b helper \texttt{isDefEq} \\
Formal Guarantee & Theorem~1 output-seam soundness & Policy completeness over definitional clones \\
Controlled Matrix ($N=168$) & $132/168$ ($78.6\%$); $0/72$ benign FR & $144/168$ ($85.7\%$); $0/72$ benign FR \\
Real-LLM Gamed ($21$) & $20/21$ ($95.2\%$) caught & $21/21$ ($100.0\%$) caught \\
Real-LLM Faithful ($12$) & $0/12$ ($0.0\%$) false rejects & $7/12$ ($58.3\%$) closed-form FR \\
Recommended Pipeline Role & Default CI gate for general \& algebraic synthesis & High-assurance gate for multi-helper algorithmic synthesis \\
\bottomrule
\end{tabular}
\end{table}